\documentclass[times, twoside]{StyleArXiv}
\usepackage{booktabs}
\usepackage{multicol,multirow}
\usepackage{orcidlink}
\usepackage{subcaption}
\usepackage{cleveref}
\usepackage{graphicx}%
\usepackage{multirow}%
\usepackage{amsmath,amssymb,amsfonts}%

\leadauthor{Mishra et al.} 

\begin{document}

\title{DSTFT: A Dual-Stream Time-Frequency Transformer for EEG-Based Alzheimer's and Frontotemporal Dementia Detection}
\shorttitle{DSTFT: A Dual-Stream Time-Frequency Transformer for EEG-Based Alzheimer's and Frontotemporal Dementia Detection}

\author[1]{Narendra~Natha~Mishra~\orcidlink{0009-0007-1963-626X}}
\author[1]{Yashwant~Gutulla~\orcidlink{0009-0006-2890-6084}}
\author[2,\Letter]{Gourav~Siddhad~\orcidlink{0000-0001-5883-3863}}
\affil[1]{School of Computer Science and Information Technology, Symbiosis University of Applied Sciences, Indore, 453112, India}
\affil[2]{Department of Computer Science and Engineering, Indian Institute of Technology, Roorkee, 247667, India}
    
\maketitle



\begin{abstract}
Differentiating Alzheimer's disease (AD) from frontotemporal dementia (FTD) is a clinical priority because their long-term prognoses and pharmacological interventions differ, yet their early cognitive and electrophysiological signatures overlap. Electroencephalography (EEG) is a non-invasive, low-cost modality well suited to support differential screening, but most deep architectures for EEG either operate in the temporal or the spectral domain, not both. We propose the Dual-Stream Time-Frequency Transformer (DSTFT), a compact architecture that processes raw EEG and its logarithmic magnitude spectrum through two parallel convolutional branches, fuses the resulting features with a learned multiplicative gating mechanism, and refines the joint representation with a two-layer pre-norm Transformer encoder. Training-time band-specific spectral noise injection perturbs FFT-bin-fraction-defined partitions of the EEG spectrum with magnitudes scaled by cumulative-FFT-bin fraction, encouraging representations that are invariant to plausible spectral variation. We evaluate DSTFT against EEGNet, ShallowFBCSPNet, and EEGConformer under strict subject-independent 5-fold cross-validation on the public ADFTD dataset across four binary classification tasks. DSTFT, with 9,762 parameters, attains the highest accuracy on the two clinically most demanding tasks: AD vs FTD (59.68 $\pm$ 4.82\%) and Dementia vs Control screening (73.32 $\pm$ 4.96\%), while being 3 to 9 times smaller than the CNN and Transformer baselines, respectively.
\end{abstract}


\begin{corrauthor}
g\_siddhad{\at}cs.iitr.ac.in
\end{corrauthor}


\section{Introduction}
\label{sec:intro}

Alzheimer's disease (AD) and frontotemporal dementia (FTD) together account for the majority of late-onset neurodegenerative dementia cases worldwide~\cite{masters2015}. Although their clinical management and therapeutic targets diverge, the early-stage cognitive and behavioural profiles of AD and FTD overlap substantially, making differential diagnosis a long-standing clinical problem~\cite{vecchio2013resting}. Resting-state EEG provides millisecond temporal resolution at low cost and is therefore a strong candidate for non-invasive screening, where quantitative biomarkers of neurodegeneration have been established across multiple groups~\cite{jeong2004eeg, tzimourta2019eeg}.

The electrophysiological signatures of dementia in resting EEG are well characterised. AD is associated with a generalised slowing of background activity, expressed as elevated delta ($\delta$, 1--4~Hz) and theta ($\theta$, 4--8~Hz) power with reductions in alpha ($\alpha$, 8--13~Hz) and beta ($\beta$, 13--30~Hz) power~\cite{jeong2004eeg, vecchio2013resting, safi2021early}. FTD shares some slowing features but exhibits frontal-dominant theta changes and asymmetric patterns that, in principle, distinguish it from AD~\cite{vecchio2013resting}. Resolving these asymmetries from a small, single-site EEG dataset remains difficult; doing so requires models that capture both local temporal dynamics and frequency-resolved spectral structure simultaneously.

Deep learning for EEG-based dementia detection has progressed in three identifiable phases. Early work relied on handcrafted spectral and statistical features with conventional classifiers~\cite{safi2021early, stam2007small, zolfaghari2026integrating, ozbek2021resting, tzimourta2019eeg}. The second phase introduced compact convolutional networks, notably EEGNet~\cite{lawhern2018eegnet} and ShallowFBCSPNet~\cite{schirrmeister2017deep} that learn spatial-temporal filters end-to-end and remain strong baselines~\cite{roy2019deep, lotte2018review}. The third phase adapted Transformer architectures for EEG, including EEG-Conformer~\cite{song2022eeg} and Medformer~\cite{wang2024medformer}, on top of the general sequence-to-sequence formulation~\cite{vaswani2017attention, nie2022time, liu2024itransformer, zhang2023crossformer}.

Despite this progress, several notable limitations persist in the recent literature. First, most existing models operate exclusively in a single domain—relying on either raw time series or pre-computed time-frequency representations—thereby leaving complementary cross-domain information unexploited. Second, current approaches frequently suffer from task-complexity degradation. While binary screening accuracies often exceed 95\%, performance typically drops by 10 to 25 percentage points when models are tasked with subtype differentiation, such as distinguishing between AD and FTD in the absence of healthy controls~\cite{miltiadous2023dice, khan2025explainable, alkhrijah2025adnet, singh2025conect}. Third, state-of-the-art architectures exhibit severe parameter inefficiency; for example, high-capacity EEG Transformers carry millions of parameters (e.g., 12.48M for Medformer), making them computationally prohibitive for point-of-care or wearable deployments. Finally, many studies still rely on subject-dependent evaluation protocols, which permit inter-subject data leakage across folds and systematically inflate reported generalization capabilities.

We address these limitations with the Dual-Stream Time-Frequency Transformer (DSTFT). DSTFT processes the raw time-domain EEG and its logarithmic magnitude spectrum through two parallel convolutional branches, fuses the two representations with a learned multiplicative gating mechanism (not a cross-attention block), and refines the joint feature sequence with a two-layer pre-norm Transformer encoder. A band-specific spectral noise injection scheme adds band-scaled multiplicative noise to FFT-bin-fraction-defined partitions during training, providing a domain-informed regulariser. Our contributions are as follows.
\begin{itemize}
    \item We introduce DSTFT, a compact dual-stream architecture with 9,762 parameters that bridges the temporal and spectral domains natively, before the attention operation, through a lightweight learned gating fusion.
    \item We describe a band-specific spectral noise injection scheme that perturbs band partitions defined by cumulative FFT-bin percentages with magnitudes scaled per band; these partitions are an FFT-bin-fraction discretisation of the spectrum rather than the canonical physiological Hz bands.
    \item We report a four-task benchmark on ADFTD, demonstrating that DSTFT attains the highest accuracy on the two clinically most demanding tasks (AD vs FTD and Dementia vs Control) while being 3 to 9 times smaller than the CNN and Transformer baselines.
\end{itemize}

Rest of the paper is organized as follows: Section~\ref{sec:related} reviews prior methods for EEG-based dementia detection. Section~\ref{sec:methodology} presents the DSTFT architecture and its dual-stream gated fusion design. Section~\ref{sec:experimental-design} describes the ADFTD dataset, the standardised preprocessing pipeline, and the experimental setup. Section~\ref{sec:results} reports the four-task benchmark results. Section~\ref{sec:discussion} discusses the findings and limitations. Section~\ref{sec:conclusion} concludes the paper.


\section{Related Work}
\label{sec:related}


Before the deep learning era, EEG-based dementia classification relied on handcrafted features such as spectral band powers, Hjorth parameters, and inter-band correlations. Safi and Safi~\cite{safi2021early} combined spectral powers, Shannon entropy, and Hjorth parameters in a machine-learning pipeline. Stam et al.~\cite{stam2007small} demonstrated that synchronization likelihood and phase-lag indices separate AD from healthy controls, motivating functional connectivity features. More recent work by Zolfaghari et al.~\cite{zolfaghari2026integrating} integrates attractor dynamics with connectivity features. Akbar et al.~\cite{akbar2026deep} combine deep CNN features with an SVM head and apply SHAP-based explanations. While these pipelines give interpretable outputs, they require careful preprocessing and substantial domain expertise~\cite{lotte2018review}.

Deep convolutional networks have become the standard for EEG decoding because they learn hierarchical spatial-temporal filters directly from minimally processed signals~\cite{roy2019deep, lotte2018review}. EEGNet~\cite{lawhern2018eegnet} pairs a temporal convolution with a depthwise spatial convolution that learns optimal electrode weightings per band, followed by a separable convolution for compact mixing; the model carries only $\sim$1.5K parameters for the 19-channel, 128-sample inputs used here. ShallowFBCSPNet~\cite{schirrmeister2017deep} emulates the classical Filter Bank Common Spatial Patterns pipeline by stacking a wide temporal convolution , a spatial convolution, a squaring non-linearity, mean pooling, and logarithmic compression to approximate log-bandpower features. With $\sim$31.7K parameters, ShallowFBCSPNet has an inductive bias that aligns with the spectral slowing observed in dementia, which makes it a strong baseline for binary screening. Both models are local: they capture spatial-temporal patterns but cannot directly model long-range inter-electrode dependencies relevant to differentiating AD from FTD~\cite{vecchio2013resting}.

The Transformer~\cite{vaswani2017attention} models long-range dependencies through self-attention. PatchTST~\cite{nie2022time} showed that patching continuous time series reduces compute and improves forecasting; iTransformer~\cite{liu2024itransformer} inverts the embedding so that entire channel time-series become tokens, an idea particularly relevant to multi-channel EEG; Crossformer~\cite{zhang2023crossformer} introduces cross-dimension attention for joint temporal-channel modelling. For EEG specifically, EEG-Conformer~\cite{song2022eeg} pairs a shallow convolutional front-end with a two-layer Transformer encoder, yielding $\sim$88.4K parameters. Medformer~\cite{wang2024medformer} uses multi-granularity patching (12.48M parameters) but still exhibits large degradation under multi-class evaluation and does not report calibration metrics.

Recent work has explored dual-input and hybrid designs. Miltiadous et al.~\cite{miltiadous2023dice} proposed DICE-Net, a dual-input CNN-Transformer that fuses relative band power and spectral coherence features and reports 83.28\% binary accuracy under leave-one-subject-out evaluation, but degrades on the three-class task and depends on handcrafted inputs. Stefanou et al.~\cite{stefanou2025novel} applied CNNs to STFT spectrograms and reach 79.45\% binary accuracy while sacrificing temporal resolution. Shan et al.~\cite{shan2022spatial} used spatial-temporal graph convolutional networks for inter-electrode connectivity at high compute cost; Khan et al.~\cite{khan2025explainable} introduced an explainable deep framework; Zanola et al.~\cite{zanola2025xeegnet} proposed xEEGNet for interpretable classification. Alkhrijah et al.~\cite{alkhrijah2025adnet}, Singh et al.~\cite{singh2025conect}, and Xu et al.~\cite{xu2025multi} proposed 1D-CNN fusion, weighted network features, and multi-frequency graph convolution respectively. Kachare et al.~\cite{kachare2024steadynet} presented STEADYNet.

\begin{figure*}[!t]
\centering
\includegraphics[width=0.8\textwidth]{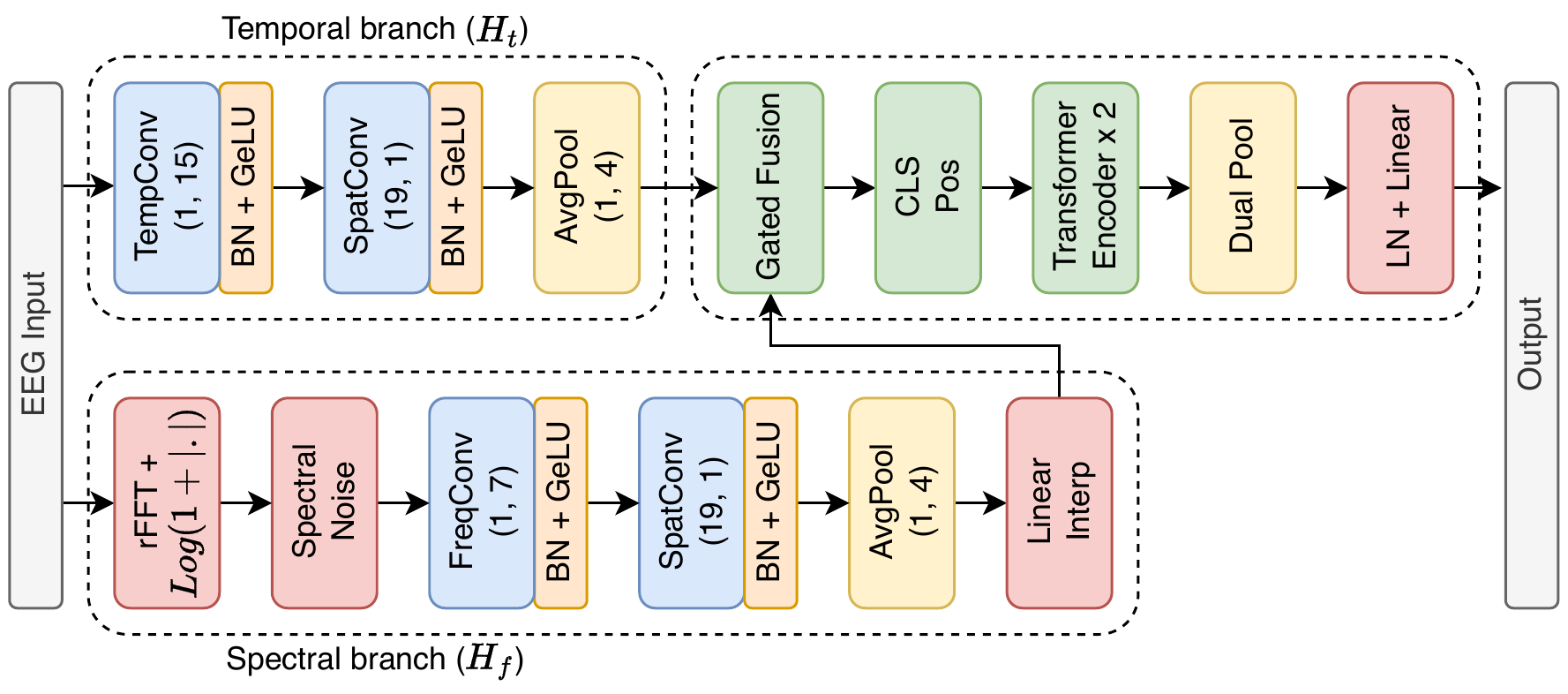}
\caption{Architecture of the proposed Dual-Stream Time-Frequency Transformer (DSTFT). The temporal branch (top) processes raw EEG through temporal and spatial convolutions. The spectral branch (bottom) computes the log-magnitude rFFT, applies band-specific spectral noise injection during training, and processes the result through parallel convolutions. Both streams are aligned via linear interpolation and fused through a learned gating mechanism. The fused representation is augmented with a class token and positional embeddings, then refined by a two-layer pre-norm Transformer encoder. A dual-pooling head combines the class token with sequence-mean features for classification.}
\label{fig:dstft_arch}
\end{figure*}

On the time-frequency side, Stefanou et al.~\cite{stefanou2025novel} belong to this cluster. Closer to our design, Hu et al.~\cite{hu2026gcaf} recently proposed GCAF-Net, a geometry-informed cross-attention fusion graph neural network that fuses band-power-ratio and functional connectivity features through a Bidirectional Cross-Attention Block and reports 97\% / 98.69\% accuracy on the OpenNeuro and BrainLat datasets respectively. GCAF-Net therefore represents the contemporary upper bound for cross-attention-based fusion, but at the cost of cross-attention memory and graph computation, and on datasets other than ADFTD. Our design explores the opposite end of the fusion design space: a learned multiplicative gate provides a per-position, per-dimension convex combination of temporal and spectral features with an order of magnitude fewer parameters.

A limitation common to nearly all prior methods is severe degradation under AD vs FTD subtype differentiation, which reflects the neurophysiological overlap of the two dementias in lower-frequency bands~\cite{vecchio2013resting}. Most methods also operate in a single domain, lack spectral regularisation informed by cumulative-frequency-bin partitioning of the FFT spectrum, and do not report multi-task benchmarks. DSTFT addresses these gaps by combining temporal and spectral processing natively inside a single architecture and applying band-scaled noise regularisation, with all training-time hyperparameters held constant across tasks.

AD and FTD share several electrophysiological features, including elevated slow-wave activity and reduced alpha power, but differ in their spatial distribution and asymmetry: AD typically shows diffuse slowing with temporo-parietal predominance, whereas FTD shows frontal-dominant slowing~\cite{vecchio2013resting, jeong2004eeg}. The ADFTD dataset reflects this overlap, with classes that are well separated from controls in the alpha band but heavily overlapping in lower-frequency bands. Resolving this overlap is the central motivation for the dual-stream design.


\section{Methodology}
\label{sec:methodology}

The core design principle of DSTFT is to extract features from both the temporal and the spectral domains through parallel branches and fuse them before global context modelling via self-attention. Figure~\ref{fig:dstft_arch} gives a complete architectural overview.

\subsection{Problem Formulation}
\label{sec:problem}

Let $X \in \mathbb{R}^{C \times T}$ denote a preprocessed EEG epoch with $C = 19$ channels and $T = 128$ time samples. The classification objective is to learn a mapping $f_\theta: \mathbb{R}^{C \times T} \rightarrow \mathbb{R}^{K}$, where $K = 2$ is the number of target classes, parameterised by $\theta$.

\subsection{Temporal Branch}
\label{sec:branch-temporal}

The temporal branch processes the raw EEG. The input $X$ is unsqueezed to a 4D tensor $X' \in \mathbb{R}^{1 \times C \times T}$. A temporal convolution with kernel size $(1, 15)$ and $F_1 = 4$ filters captures temporal dynamics across a $\sim$117~ms receptive field (with zero-padding $(0, 7)$ to preserve length):
\begin{equation}
    Z_t^{(1)} = \text{GELU}\bigl(\text{BN}(W_t * X')\bigr),
    \quad W_t \in \mathbb{R}^{4 \times 1 \times 1 \times 15}.
    \label{eq:time_conv1}
\end{equation}
A spatial convolution with kernel $(C, 1)$ integrates information across all 19 electrodes and projects to $d_{\text{model}} = 16$ feature maps:
\begin{equation}
    Z_t^{(2)} = \text{GELU}\bigl(\text{BN}(W_s * Z_t^{(1)})\bigr),
    \quad W_s \in \mathbb{R}^{16 \times 4 \times 19 \times 1}.
    \label{eq:time_conv2}
\end{equation}
Average pooling with kernel $(1, 4)$ reduces the temporal dimension by a factor of four, yielding $H_t \in \mathbb{R}^{B \times L_t \times d}$ with $L_t = 32$ and $d = 16$.

\subsection{Spectral Branch}
\label{sec:branch-spectral}

The spectral branch operates on the magnitude of the real-valued Fast Fourier Transform along the temporal axis:
\begin{equation}
    X_f = \log\!\bigl(1 + |\text{rFFT}(X, \text{dim}=-1)|\bigr) \in \mathbb{R}^{C \times L_f},
    \label{eq:rfft}
\end{equation}
where $L_f = \lfloor T/2 \rfloor + 1 = 65$ is the number of frequency bins. The $\log(1 + \cdot)$ compression stabilises the dynamic range of spectral magnitudes.

\subsubsection{Band-Specific Spectral Noise Injection}
\label{sec:noise}

During training we inject multiplicative Gaussian noise whose standard deviation is scaled to the physiological variability of each band partition:
\begin{equation}
    \tilde{X}_f^{(b)} = X_f^{(b)} \cdot \bigl(1 + \epsilon_b \cdot \mathcal{N}(0, I)\bigr),
    \label{eq:spectral_noise}
\end{equation}
where $b \in \{\delta, \theta, \alpha, \beta, \gamma\}$. The band partition follows the cumulative frequency boundaries $0$--$10\%$ for $\delta$, $10$--$25\%$ for $\theta$, $25$--$40\%$ for $\alpha$, $40$--$70\%$ for $\beta$, and $70$--$100\%$ for $\gamma$, with the per-band noise scales $\epsilon_\delta = 0.005$, $\epsilon_\theta = 0.008$, $\epsilon_\alpha = 0.010$, $\epsilon_\beta = 0.015$, $\epsilon_\gamma = 0.020$. Higher-frequency bands receive larger perturbations because they exhibit greater natural variability and are more susceptible to residual muscular contamination~\cite{vecchio2013resting}. The noise is disabled at inference.

The perturbed spectral representation is processed by a frequency-axis convolution branch with kernel $(1, 7)$, a spatial convolution $(C, 1)$, and average pooling $(1, 4)$, yielding $H_f \in \mathbb{R}^{B \times L_f' \times d}$ with $L_f' = 16$ and $d = 16$.

\subsection{Dynamic Sequence Alignment}
\label{sec:align}

Because the temporal and spectral branches produce sequences of different lengths ($L_t = 32$ vs $L_f' = 16$), the spectral stream is linearly interpolated along the time axis to match $L_t$:
\begin{equation}
    H_f^{\text{aligned}} = \text{Interpolate}(H_f, \text{size}=L_t, \text{mode}=\text{`linear'}).
    \label{eq:align}
\end{equation}

\subsection{Gated Fusion}
\label{sec:fusion}

The two aligned streams are fused through a learned multiplicative gating mechanism, not through a cross-attention block. First, the element-wise interaction captures cross-domain correlations:
\begin{equation}
    G = \sigma\bigl(W_g (H_t \odot H_f^{\text{aligned}}) + b_g\bigr),
    \quad W_g \in \mathbb{R}^{d \times d},
    \label{eq:gate}
\end{equation}
where $\odot$ denotes the Hadamard product and $\sigma$ is the sigmoid. The fused representation is then a convex combination:
\begin{equation}
    H_{\text{fused}} = G \odot H_t + (1 - G) \odot H_f^{\text{aligned}}.
    \label{eq:fused}
\end{equation}
The gate allows the network to weight temporal and spectral features on a per-position, per-dimension basis without the quadratic memory cost of cross-attention.

\subsection{Transformer Encoder}
\label{sec:transformer}

A learnable class token $z_{\text{cls}} \in \mathbb{R}^{1 \times d}$ is prepended to the fused sequence, and learnable positional embeddings $P \in \mathbb{R}^{(L_t+1) \times d}$ are added:
\begin{equation}
    S = [z_{\text{cls}}; H_{\text{fused}}] + P.
    \label{eq:cls}
\end{equation}
The sequence is processed by a two-layer pre-norm Transformer encoder with $d_{\text{model}} = 16$, $n_{\text{heads}} = 2$, and feed-forward dimension $d_{\text{ff}} = 60$:
\begin{align}
    S' \&= S + \text{MHA}\!\bigl(\text{LN}(S)\bigr), \label{eq:mha} \\
    S'' \&= S' + \text{FFN}\!\bigl(\text{LN}(S')\bigr). \label{eq:ffn}
\end{align}
Here MHA denotes multi-head self-attention and FFN denotes the position-wise feed-forward network with GELU activation.

\subsection{Dual-Pooling Classification Head}
\label{sec:head}

The final representation mixes the class token with the global sequence mean:
\begin{equation}
    z = \tfrac{1}{2}\,S''_0 + \tfrac{1}{2}\,\tfrac{1}{L_t}\sum_{i=1}^{L_t} S''_i,
    \label{eq:pool}
\end{equation}
followed by LayerNorm, dropout with $p = 0.25$, and a linear projection to $K$ classes.


\section{Experimental Design}
\label{sec:experimental-design}

\subsection{Dataset and Preprocessing}
\label{sec:dataset}

All experiments use the ADFTD dataset~\cite{miltiadous2023data}, a publicly available collection of resting-state EEG from 88 subjects recorded at 500~Hz on a Nihon Kohden EEG-2100 system using 19 scalp electrodes placed according to the international 10--20 system (Fp1, Fp2, F3, F4, C3, C4, P3, P4, O1, O2, F7, F8, T3, T4, T5, T6, Fz, Cz, Pz). Each subject contributed an eyes-closed resting-state recording. The cohort comprises 36 subjects with Alzheimer's disease (13 male / 23 female, mean age $66.4 \pm 7.9$ years, mean MMSE $17.75 \pm 4.5$), 23 subjects with frontotemporal dementia (14 male / 9 female, mean age $63.6 \pm 8.2$ years, mean MMSE $22.17 \pm 8.22$), and 29 healthy controls (18 male / 11 female, mean age $67.9 \pm 5.4$ years, MMSE $30.00$). Diagnostic labels follow the clinical adjudication reported by the data providers.

We use a standardised preprocessing pipeline implemented in EEGLAB~\cite{delorme2004eeglab}. First, the raw 500~Hz recordings are bandpass-filtered with a zero-phase 4th-order Butterworth filter between 0.5 and 45~Hz to preserve the five canonical EEG frequency bands while removing DC drift and high-frequency muscle artefacts~\cite{tzimourta2019eeg}. The filtered signals are then re-referenced to the A1--A2 mastoid average to match the ADFTD acquisition protocol~\cite{miltiadous2023data}. Next, the continuous EEG is resampled to 128~Hz and segmented into 1-second epochs with 50~percent overlap (stride = 0.5~s, 64 samples); each epoch inherits its subject's diagnostic label. Finally, channel-wise z-score normalisation is applied within each epoch:
\begin{equation}
    \hat{x}_c(t) = \frac{x_c(t) - \mu_c}{\sigma_c + \epsilon},
    \label{eq:znorm}
\end{equation}
where $\mu_c$ and $\sigma_c$ are the channel-wise mean and standard deviation computed within the epoch and $\epsilon = 10^{-6}$. Fold-wise normalisation statistics are computed on the training partition only, so no information leaks across epochs or subjects.

\begin{table*}[!t]
\centering
\caption{Classification accuracy (\%) and macro-F1 (\%) $\pm$ standard deviation across five subject-independent folds for binary tasks on ADFTD}
\label{tab:results}
\resizebox{\textwidth}{!}{
\begin{tabular}{lcccccc}
\toprule
 & & \textbf{Task 1 (AD vs CN)} & \textbf{Task 2 (FTD vs CN)} & \textbf{Task 3 (AD vs FTD)} & \textbf{Task 4 (Dem vs CN)} \\
\cmidrule(lr){3-3}\cmidrule(lr){4-4}\cmidrule(lr){5-5}\cmidrule(lr){6-6}
\textbf{Model} & \textbf{Params} & Acc / F1 & Acc / F1 & Acc / F1 & Acc / F1 \\
\midrule
EEGNet~\cite{lawhern2018eegnet}      & 1.5K   & 73.35$\pm$7.62 / 72.39$\pm$7.65 & 67.23$\pm$9.64 / 66.29$\pm$9.34 & 54.99$\pm$10.29 / 51.17$\pm$11.08 & 68.15$\pm$3.19 / 63.37$\pm$3.98 \\
ShallowFBCSPNet~\cite{schirrmeister2017deep} & 31.7K  & \textbf{74.21$\pm$7.05} / \textbf{73.42$\pm$7.04} & \textbf{67.94$\pm$4.56} / \textbf{66.44$\pm$4.02} & 57.21$\pm$8.22 / \textbf{52.10$\pm$7.26} & 71.80$\pm$5.17 / 65.46$\pm$6.12 \\
EEGConformer~\cite{song2022eeg}   & 88.4K  & 73.66$\pm$8.80 / 73.25$\pm$8.64 & 65.51$\pm$2.75 / 63.41$\pm$4.15 & 56.31$\pm$7.10 / 50.57$\pm$8.42 & 72.77$\pm$3.59 / \textbf{68.18$\pm$6.87} \\
\midrule
\textbf{DSTFT (Ours)}          & \textbf{9.8K} & 66.14$\pm$8.06 / 63.55$\pm$9.48 & 67.43$\pm$9.03 / 65.82$\pm$8.16 & \textbf{59.68$\pm$4.82} / 51.29$\pm$6.90 & \textbf{73.32$\pm$4.96} / 62.34$\pm$11.53 \\
\bottomrule
\end{tabular}}
\end{table*}

\subsection{Data Augmentation}
\label{sec:aug}

Three stochastic augmentation operations are applied during training. Additive Gaussian noise ($p = 0.5$) perturbs the input as $X \leftarrow X + 0.05 \cdot \mathcal{N}(0, I)$; this noise-as-regulariser choice is motivated by mixup-style input perturbation~\cite{zhang2017mixup}, which has been shown to improve generalisation when input distributions are heterogeneous. Channel dropout ($p = 0.3$) independently zeros each channel with probability $0.1$, simulating electrode malfunction or temporary loss of contact. Temporal cutout ($p = 0.3$) zeros a contiguous block of $\lfloor 0.1 \cdot T \rfloor = 12$ samples at a random temporal offset, forcing the network to generalise under local temporal dropouts.

\subsection{Classification Tasks}
\label{sec:tasks}

We define four binary classification tasks that span increasing difficulty and clinical relevance. Task~1 (AD vs. CN) is binary screening for Alzheimer's disease against healthy controls. Task~2 (FTD vs. CN) is binary screening for frontotemporal dementia against healthy controls. Task~3 (AD vs. FTD) is direct subtype differentiation without healthy controls---the task most relevant to clinical differential diagnosis and the most difficult because the two dementia classes overlap. Task~4 (Dementia vs. CN) merges the AD and FTD subjects into a single Dementia class, reflecting the practical first-line screening question.

The same set of 88 subjects contributes to every task; the difference lies in which subject pairs are pooled and how labels are remapped. The 3-class AD/FTD/CN task (with the same three classes simultaneously) is reported separately as a limitation because DSTFT underperforms on it.

\subsection{Baseline Architectures}
\label{sec:baselines}

We compare DSTFT against three established baselines that span the design spectrum for EEG decoding. EEGNet~\cite{lawhern2018eegnet} ($\sim$1.5K parameters) uses a temporal convolution ($k = 64$, $F_1 = 8$), a depthwise spatial convolution ($D = 2$), and a separable convolution ($F_2 = 16$) for compact cross-band spatial-temporal filtering. ShallowFBCSPNet~\cite{schirrmeister2017deep} ($\sim$31.7K parameters) uses a wide temporal convolution ($k = 25$, 40 filters), a spatial convolution (40 filters), a squaring non-linearity, mean pooling ($k = 75$, stride 15), and logarithmic compression to approximate log-bandpower features. EEGConformer~\cite{song2022eeg} ($\sim$88.4K parameters) combines a convolutional front-end (temporal $k = 25$ + spatial, 40 filters) with a two-layer Transformer encoder ($d_{\text{model}} = 40$, $n_{\text{heads}} = 2$, $d_{\text{ff}} = 256$).

\subsection{Training and Evaluation Protocol}
\label{sec:training}

All models share the same training hyperparameters to isolate architectural effects from optimisation effects. We use AdamW with initial learning rate $\eta_0 = 1 \times 10^{-3}$ and weight decay $\lambda = 1 \times 10^{-2}$. The learning rate follows a cosine annealing schedule with linear warmup over the first 10 epochs with 100 total epochs. All models use a batch size of $32$, a model-internal dropout of $0.40$, and a fixed random seed of $1607$ for full reproducibility. The patience-based early-stopping budget is $50$ epochs. The implementations rely on PyTorch, NumPy, scikit-learn, and MNE-Python.

We use strict 5-fold Stratified Group K-Fold cross-validation, where groups correspond to subject identifiers. All epochs from a given subject appear in exactly one fold, preventing subject-level data leakage. Within each fold, fold-wise normalisation statistics ($\mu$, $\sigma$) are computed solely on the training partition, ensuring zero leakage of validation information. The same five folds are used for all models and all four binary tasks. We use weighted cross-entropy to mitigate class imbalance.

We report mean and standard deviation of per-fold validation accuracy and macro-averaged F1 across the five folds. Because the dataset is small and subject-independent, we report the validation metric rather than a held-out test metric: every subject appears in exactly one validation fold, and the reported mean reflects cross-subject generalisation.


\section{Results}
\label{sec:results}

Table~\ref{tab:results} reports mean $\pm$ standard deviation of per-fold validation accuracy and macro-F1 across the five subject-independent folds for all four binary classification tasks.

DSTFT attains the highest accuracy on the two clinically most demanding tasks: Task~3 (AD vs FTD subtype differentiation, $59.68 \pm 4.82\%$) and Task~4 (Dementia vs Control screening, $73.32 \pm 4.96\%$). On the two easier binary tasks (AD vs CN, FTD vs CN), DSTFT is competitive but does not lead: ShallowFBCSPNet attains the highest accuracy on Task~1 ($74.21 \pm 7.05\%$) and a comparable accuracy on Task~2 ($67.94 \pm 4.56\%$); the difference between DSTFT ($67.43 \pm 9.03\%$) and ShallowFBCSPNet on Task~2 is within one standard deviation.

On macro-F1, DSTFT does not lead on any task. Its closest result is on Task~3 (AD vs FTD subtype differentiation), where DSTFT ($51.29 \pm 6.90$) is $0.81$ percentage points below ShallowFBCSPNet ($52.10 \pm 7.26$) but within one standard deviation of all three baselines. On Task~4 (Dementia vs CN screening), DSTFT's F1 ($62.34 \pm 11.53$) is substantially lower than its accuracy ($73.32 \pm 4.96\%$), reflecting per-fold variability that is consistent with the small validation set size rather than with systematic misclassification.

While DICE-Net~\cite{miltiadous2023dice} reports higher absolute binary accuracy (83.28\%), it employs a leave-one-subject-out protocol with handcrafted spectral coherence features, making direct comparison difficult. Our results use a stricter subject-independent 5-fold protocol with no handcrafted features. Crucially, DSTFT achieves competitive performance with only $\sim$9.8K parameters, making it orders of magnitude more efficient than prior Transformer-based approaches such as Medformer (12.48M) and ADformer~\cite{zhu2024adformer} (4.8M). GCAF-Net~\cite{hu2026gcaf} reports 97\%/98.69\% accuracy, but on the ds004504 and BrainLat datasets rather than ADFTD and under a different protocol, so direct numerical comparison is not meaningful.


Established CNNs remain strong on the easier binary tasks: ShallowFBCSPNet attains the highest accuracy on Tasks 1 and 2, and its inductive bias toward log-bandpower features aligns with the spectral slowing observed in dementia-related EEG~\cite{jeong2004eeg, safi2021early}. DSTFT and EEGConformer, which add attention-based global context modelling, gain their advantage on the more difficult subtype task, where long-range inter-electrode dependencies become important. This suggests that appropriate domain-specific inductive biases, rather than raw model capacity, drive subtype discrimination.


\section{Discussion}
\label{sec:discussion}

\subsection{Dual-Domain Information Fusion}
\label{sec:discussion-fusion}

The strongest results of DSTFT occur on the tasks where temporal and spectral information provide complementary evidence. On the AD vs FTD subtype task, where neither domain alone provides a clean separation, the learned multiplicative gate is forced to balance the two streams and to discover the spectral asymmetries that distinguish the two dementias~\cite{vecchio2013resting}. On the easier AD vs CN and FTD vs CN screening tasks, where one representation is largely sufficient, the gate can saturate toward either branch and the advantage of joint processing shrinks. This behaviour is consistent with the design intent of DSTFT and with the trade-off observed in the contemporary GCAF-Net, where heavier cross-attention fusion is paired with correspondingly larger feature inputs~\cite{hu2026gcaf}.

\subsection{Band-Specific Spectral Noise Injection}
\label{sec:discussion-noise}

The band-scaled noise injection scheme has two purposes: to regularise the spectral branch against overfitting to spurious frequency-specific patterns, and to encode prior knowledge about the spectral variability of each band. The per-band noise scale rises from $\epsilon_\delta = 0.005$ through $\epsilon_\theta = 0.008$, $\epsilon_\alpha = 0.010$, $\epsilon_\beta = 0.015$, to $\epsilon_\gamma = 0.020$, where the bands are defined by cumulative FFT-bin fractions (0--10\,\%, 10--25\,\%, 25--40\,\%, 40--70\,\%, 70--100\,\%) rather than by canonical physiological Hz ranges. The increasing scale with bin index mirrors the greater natural variability and muscular susceptibility of higher-frequency bins~\cite{vecchio2013resting}. Combined with the additive Gaussian input noise in the temporal branch, the augmentation strategy follows the input-perturbation principle of mixup-style regularisation~\cite{zhang2017mixup} but with domain-appropriate magnitudes.

\subsection{Limitations}
\label{sec:limitations}

We identify four limitations that bound the scope of the present results. First, the headline binary-task table deliberately omits the 3-class AD vs FTD vs CN task; on this task DSTFT attains $47.20 \pm 9.53\%$ accuracy, whereas EEGNet attains $53.00 \pm 5.81\%$, so DSTFT loses on the 3-class task. This is consistent with the observation that DSTFT's advantage lies in fusing complementary information across the two domains, and the 3-class task introduces additional class overlap that neither dual-domain fusion nor the other small baselines resolve. Second, all experiments are conducted on the ADFTD dataset of 88 subjects recorded at a single site on a single EEG device. Although the strict subject-independent 5-fold cross-validation controls for inter-subject leakage, the results do not reflect cross-site, cross-device, or cross-population generalisation; validation on independent cohorts (for example, the BrainLat or ds004504 datasets used by~\cite{hu2026gcaf}) is needed before clinical claims can be supported. Third, no held-out dataset outside ADFTD is evaluated: the reported numbers reflect in-distribution cross-validation rather than out-of-distribution generalisation, and may not transfer to recordings acquired under different acquisition protocols. Fourth, each model is evaluated with a single, fixed hyperparameter configuration. We did not perform nested tuning or per-task hyperparameter search; the headline comparison therefore reflects the chosen production configuration rather than the best possible configuration for each model, and per-model or per-task tuning could shift absolute accuracies and would be needed to claim a definitive ranking.


\section{Conclusion}
\label{sec:conclusion}

We have presented the Dual-Stream Time-Frequency Transformer (DSTFT), a compact architecture for EEG-based neurodegenerative disease screening and differential diagnosis. DSTFT processes raw temporal EEG and its logarithmic magnitude spectrum through two parallel convolutional branches, fuses them with a learned multiplicative gating mechanism, and refines the joint sequence with a two-layer pre-norm Transformer encoder. A band-specific spectral noise injection scheme adds band-scaled multiplicative noise to FFT-bin-fraction-defined partitions during training. With 9,762 trainable parameters, DSTFT attains the highest accuracy on the two clinically most demanding binary tasks (AD vs FTD subtype differentiation and Dementia vs Control screening) on ADFTD under strict subject-independent 5-fold cross-validation, while remaining 3 to 9 times smaller than the CNN and Transformer baselines.

The principal practical implication is that explicit, lightweight fusion of temporal and spectral domains before the attention operation provides a useful inductive bias for dementia subtype discrimination, where neither domain alone is sufficient. Future work will focus on (1) extending the evaluation to larger multi-center datasets to assess cross-site generalizability, (2) exploring multi-modal integration with structural MRI or clinical metadata, and (3) investigating attention-based interpretability methods to identify the spectral and temporal features most discriminative for AD vs FTD differentiation. Open challenges include external validation across independent cohorts, evaluation under cross-site and cross-device protocols, and joint training with auxiliary supervision such as diagnostic uncertainty or longitudinal progression.


\section*{Bibliography}
\bibliography{references}


\end{document}